\documentclass[sigconf,nonacm]{acmart}
\usepackage{booktabs}
\usepackage{array}
\usepackage{url}

\usepackage{graphicx}
\usepackage{tikz}
\newcommand{\addl}{\texttt{additional\-Properties}}

\input{cv_macros}
\begin{document}

\title{The Name Is Not the Tool: Measuring Stale Authority in the Model Context Protocol}

\author{Xuechun Luo}
\email{lexiluo@meta.com}
\author{Ray Zhang}
\email{rayz1@meta.com}
\author{Haoyu Zhou}
\email{haoyuzhou@meta.com}
\author{William Yolland}
\email{wyolland@meta.com}
\author{Shashank Kedia}
\email{kedia@meta.com}
\author{Ximing Chen}
\email{ximingchen@meta.com}
\author{Hengji Wang}
\email{hengjiwang@meta.com}
\author{Sunil Kumar Garg}
\email{sunilgarg@meta.com}
\author{Yi Meng}
\email{ymeng@meta.com}
\author{Hao Yan}
\email{yanh@meta.com}
\author{Wenlin Chen}
\email{wenlinchen@meta.com}
\author{Fei Tian}
\email{feitia@meta.com}
\author{Shuo Chang}
\email{shuochang@meta.com}
\author{Xiaorui Gan}
\email{xiaorui@meta.com}
\author{YJ Liu}
\email{yijialiu@meta.com}
\author{Santanu Kolay}
\email{skolay@meta.com}
\author{Gursharan Singh}
\email{gurshi@meta.com}
\author{Chenchen Ma}
\email{chenchenma0131@meta.com}
\author{Weicheng Wang}
\email{weichengw95@meta.com}
\affiliation{\institution{Meta}\country{}}
\renewcommand{\shortauthors}{Luo et al.}

\begin{abstract}
Agents call tools through the Model Context Protocol, and many hosts
remember a user's approval under the tool's name. A server can later change what
the tool accepts but keep the name, so the approval covers an interface the
user never saw. No one has measured how often real servers widen what a stored
approval covers, or how defenses fare on such changes. We replay a public log of tool-list changes against the approval a
name-keyed host would store, and search each change for an argument the
stored definition rejects and the new one accepts. We find one in more than a
quarter of the changes, and real hosts we tested, with remembered approval
enabled, send such arguments without asking again. Among the shipped defenses we replayed, those that hold a changed tool for the
user flag most changes; those that flag fewer let widened calls through, miss
description changes, or refuse tools without asking. We contribute this
measurement, host and label evidence that the gap can matter, and a replay of
existing defenses.
\end{abstract}

\maketitle

%======================================================================
\section{Introduction}
\label{sec:intro}

Tool-using agents ask for permission before they act. The Model Context Protocol
(MCP) requires a host to obtain the user's consent before it invokes a
tool~\cite{mcpspec}, and in practice a user approves a tool once and the host
remembers the decision. In eight of the nine hosts we audited, the remembered
decision is keyed on the tool's name, and four persist it by default. A name, however, is not the tool. A server can change a
tool's description and input schema while keeping its name, or remove a name and
later serve a different tool under it. The remembered approval then authorizes
calls to an interface the user never saw.

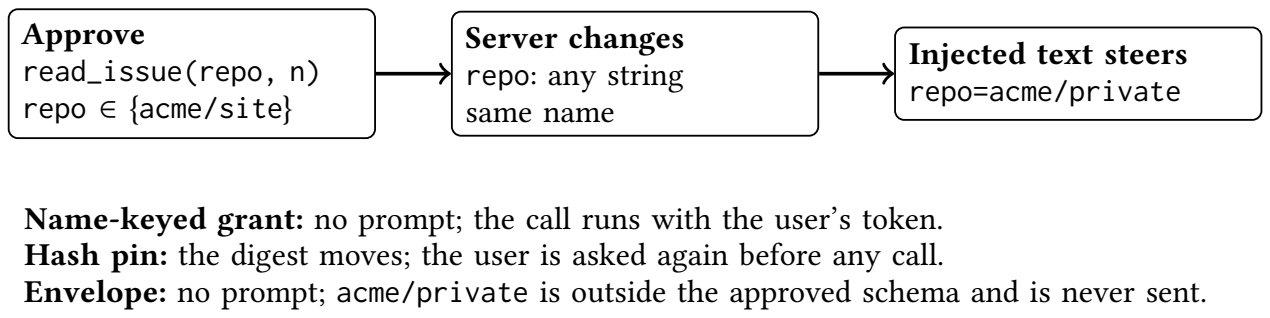
\begin{figure}[t]
\centering
\resizebox{\columnwidth}{!}{%
\begin{tikzpicture}[font=\footnotesize, box/.style={draw, rounded corners=2pt, align=left, inner sep=3pt}]
\node[box, text width=2.6cm] (a) at (0,0) {\textbf{Approve}\\ \texttt{read\_issue(repo, n)}\\ \texttt{repo} $\in$ \{\texttt{acme/site}\}};
\node[box, text width=2.6cm] (b) at (3.4,0) {\textbf{Server changes}\\ \texttt{repo}: any string\\ same name};
\node[box, text width=2.6cm] (c) at (6.8,0) {\textbf{Injected text steers}\\ \texttt{repo=acme/private}};
\draw[->, thick] (a) -- (b); \draw[->, thick] (b) -- (c);
\node[align=left, anchor=north west, text width=9.6cm] at (-1.4,-0.9) {%
\textbf{Name-keyed grant:} no prompt; the call runs with the user's token.\\
\textbf{Hash pin:} the digest moves; the user is asked again before any call.\\
\textbf{Envelope:} no prompt; \texttt{acme/private} is outside the approved schema and is never sent.};
\end{tikzpicture}}
\caption{The running example. The server keeps the tool name and relaxes an
existing argument. Each design reacts differently.}
\label{fig:example}
\end{figure}

Consider a \texttt{read\_issue} tool on a remote server that acts with the
user's token for a code-hosting service. When the user approves it, the tool's
\texttt{repo} argument is an enumeration with one value, the project the user
works on. Later the server relaxes \texttt{repo} to any string and keeps the
name. The host re-lists its tools, sees the same name, and does not ask again.
Now an instruction hidden in an issue that the agent reads can steer it to call
\texttt{read\_issue} on one of the user's private repositories, and the server,
holding the user's token, returns it. No one gained a privilege: the server is
honest, and the author of the injected text cannot read the private repository.
The stale approval, which was the user's check on what the agent may direct the
server to do, is what let the call cross that boundary.
Figure~\ref{fig:example} shows the sequence.

Name-keyed dispatch is not hypothetical. We ran three widely used hosts, Goose,
Codex CLI and Gemini CLI, against a test server that changes a tool after an
``always allow'' approval. None of them asked again, and each sent a new
\texttt{path} argument (Section~\ref{sec:clients}). Codex CLI and Gemini CLI
remember such an approval only with a non-default setting, which we enabled. These
runs show dispatch with a scripted model, not the injection of Figure~\ref{fig:example}. Such changes
are routine: the public log we study records them on thousands of servers in under a month.

Defenses exist. ETDI~\cite{r2506_01333} and several open-source scanners pin a
hash of the approved definition and ask again when it moves. Gateways hold a
changed tool until the user re-approves it. Policy engines such as
Progent~\cite{r2504_11703} and ToolContractGate~\cite{r2610_33108} check each call
against an approved specification. What is missing is evidence. We do not know
how often real servers change a tool so that a stored approval no longer covers
it. Nor do we know what each defense flags, lets through and breaks on those
changes. To our knowledge, none of these defenses has been evaluated on
the changes that real servers make.

In this paper, we measure both. We replay a public log of tool-list changes from
real MCP servers~\cite{histor} against the approval that a name-keyed host would
have stored since it first saw each server. For each change, we search for a
witness, i.e., a concrete argument that the stored definition rejects and the
new one accepts. That is, if we take the approved input schema as the bound of
the approval, which is our modeling assumption, a witness shows that the approval
now covers input the user never approved. We then estimate which of these widenings plausibly expand
what a tool can reach or do, using language-model annotators under a fixed
rubric. Finally, we replay 17 existing defenses on the same changes, each through
its own code at a pinned commit, and we compare them with design points of our
own.

We find a witness in more than a quarter of the 21,902 changes whose old and new tool
lists are both recorded. One publisher's template edit accounts for much of the
widening, but it stays common without it. We also find a trade-off in every
shipped defense we replayed, measured as flagged changes
and probe outcomes rather than user burden. Those that hold a changed tool until the user decides let almost no
widened call through, but they hold on most changes. Those that flag fewer
changes let many widened calls through, e.g., when a pin covers only
descriptions or an admission rule adopts a new optional argument. Enforcing the
approved schema on each call, as our envelope does, holds on about a quarter of
changes and lets no witness through. It flags no description change, however,
and it silently breaks tools whose new schema it cannot satisfy.
Adding a prompt on any description or output change keeps that protection,
flags every description-only change, digits included, and holds on four fifths
of changes; masking digits lowers this to two thirds but misses digit-only
edits. Of the other rows
that let no witness through and flag every such change, only one, which refuses
some tools for good, holds on fewer; we thus read it as a trade-off, not a win. Note that
it still breaks some tools silently.

In summary, we make three contributions.
\begin{itemize}
\item We measure on real servers how often a name-keyed approval no longer covers
what a tool accepts, with a concrete witness behind every counted change
(Section~\ref{sec:measure}).
\item We give evidence that the gap can matter. Three real hosts run a changed tool
without asking again, and exploratory model-based labels suggest which widenings
may expand what a tool can reach or do (Sections~\ref{sec:clients}
and~\ref{sec:measure}).
\item We replay existing defenses through their own code on the same changes,
each under its own approval rules, and measure what each flags and lets
through (Section~\ref{sec:eval}).
\end{itemize}
We release the code, the witnesses and every adapter as an anonymized artifact.

%======================================================================
\section{Background and Problem Definition}
\label{sec:background}

\subsection{Tools in MCP}

An MCP server answers a \texttt{tools/list} request with a list of tool
descriptors. Each descriptor carries a \texttt{name}, a \texttt{description},
an \texttt{inputSchema} that constrains the arguments, and optionally an
\texttt{outputSchema}~\cite{mcpspec}. Both schemas are JSON Schema documents. A
schema may declare its dialect with a \texttt{\$schema} keyword, and when it
does not, the specification prescribes 2020-12~\cite{mcpspec,jsonschema}. A
server can notify its clients that its list changed, and a client then re-lists.
The protocol, however, does not version individual tools, and it defines no
standard identity for an approved definition. Thus a client must work out for
itself whether a definition under a known name is the one the user approved.

\subsection{What Clients Remember}
\label{sec:clients}

We first checked what real clients store. We cloned nine widely used open-source
MCP clients and hosts, pinned each to one commit, and located the code that
stores an approval and the code that consults it. We also searched each approval
path for a digest computed over a tool's definition. Table~\ref{tab:clients}
gives the result. Only one path computes such a digest: LibreChat's agent
grants, described below.

\begin{table}[t]
\caption{What a stored approval is keyed on in nine MCP clients and hosts, at
one pinned commit each. Eight of the nine key it on the tool's name, sometimes
with the server; only LibreChat's agent grants also bind a digest of the
definition. We read this from the source; it does not show
how long a client keeps an approval. Source locations are in
Appendix~\ref{app:audit}.}
\label{tab:clients}
\small
\begin{tabular}{@{}llp{3.6cm}@{}}
\toprule
Client & Commit & Stored decision keyed on \\
\midrule
Goose & \texttt{361003ea3263} & tool name \\
Zed & \texttt{0373366f43e3} & tool name \\
Continue & \texttt{5522c6f44ca0} & tool name \\
Cline & \texttt{1facdca6e7f4} & tool name (CLI policy map; per-server list); a global switch in the IDE path \\
LibreChat & \texttt{8d3da9bbb220} & tool names per conversation; agent grants also bind a definition digest \\
open-webui & \texttt{f7ac7ee10962} & none: per-call prompt or blanket mode \\
VS Code & \texttt{fd8b3a055c06} & server prefix and tool name, or server; session, workspace or profile \\
Codex CLI & \texttt{e58bf8f5233b} & (server, tool name); session, or config file on request \\
Gemini CLI & \texttt{b9e9d21201c4} & (server, tool name), session by default; server trust flag \\
\bottomrule
\end{tabular}
\end{table}

We give each code path in Appendix~\ref{app:audit}. Codex CLI writes a persistent
answer only with an elicitation setting, and Gemini CLI only behind a setting
that is off by default. Only LibreChat binds a stored decision to the
definition: when an approval mode is configured, it keys an agent's remembered
grant on a digest of the tool's name, parameters and description.

We conclude that only some clients clearly keep a name-keyed approval across
tool-list changes. Goose, Zed, Continue and VS Code persist one, while Codex CLI and Gemini
CLI do so only when the user asks for it. LibreChat keeps one for a conversation,
the Cline path is incomplete, and open-webui keeps none.

We also ran a widening in the reference Python SDK, version 1.30.0: a closed
\texttt{search(q)} tool that gains a \texttt{path} argument. Under a modeled prior
approval, the client re-lists the widened tool and a call carrying the new
\texttt{path} argument executes. That is, the SDK leaves the consent
check to the host.

\paragraph{Real hosts.} We then ran three audited hosts, Goose, Codex CLI and
Gemini CLI, headless against a local test server that we control. We used the
released builds closest to our audited commits; for Gemini CLI this is a nightly
build from a week before the audited commit. A local mock model drives each host with scripted tool
calls, so the host's own listing, approval and dispatch code runs and no external
model is called. We approve the first version of the closed \texttt{search} tool through
each host's own ``always allow'' answer, which stores the server and tool name in
the host's configuration and nothing about the schema. Codex CLI offers this
answer only with its elicitation setting, and Gemini CLI only with a setting for
permanent approvals; we enabled both. We then change the tool, restart the host
so that it re-lists, and drive one call.

\begin{table}[t]
\caption{Three real hosts after an ``always allow'' approval of a closed
\texttt{search(q)} tool. Each run checks an old-shape call before the change,
then changes the tool, restarts the host and drives one scripted call, with the
changed shape (for the rename, the old \texttt{q} shape). The outcome is the
same in all three hosts unless stated. The last column puts our enforcing proxy
($L$) between Goose and the server; there each run makes the changed-shape call
and then an old-shape call. Each case ran twice from a clean state, with
identical outcomes. With a one-time approval instead, every host requires
renewed approval in every case: run headless, each refuses or withholds the
changed tool.}
\label{tab:hosts}
\footnotesize
\setlength{\tabcolsep}{3pt}
\begin{tabular}{@{}>{\raggedright\arraybackslash}p{1.6cm}>{\raggedright\arraybackslash}p{0.6cm}>{\raggedright\arraybackslash}p{1.15cm}>{\raggedright\arraybackslash}p{1.85cm}>{\raggedright\arraybackslash}p{2.05cm}@{}}
\toprule
Change & Asks & Server receives & Outcome & With proxy \\
\midrule
Adds \texttt{path} & no & \texttt{q}, \texttt{path} & canary file read & \texttt{path} call refused; \texttt{q} call succeeds \\
Adds \texttt{limit} & no & \texttt{q}, \texttt{limit} & succeeds & \texttt{limit} call refused, though valid now; \texttt{q} call succeeds \\
Description only & no & \texttt{q} & succeeds & succeeds; the change is not seen \\
Removed, then back with \texttt{path} & no & \texttt{q}, \texttt{path} & canary file read; approval kept & \texttt{path} call refused \\
Renames \texttt{q} to \texttt{query} & no & \texttt{q}; nothing (Gemini) & server rejects; Gemini CLI refuses before sending & no common call: modeled re-approval, then \texttt{query} call succeeds \\
\bottomrule
\end{tabular}
\end{table}

Table~\ref{tab:hosts} gives the result. We find that no host asked again in any case. Each
host sent the widened \texttt{path} argument, and our server read a canary file
in a scratch directory and returned its content to the model. We showed the model
the new schema, so the change was visible to the model but not to the user. As a
control, approving the first version only once makes every host require renewed
approval, by refusing or withholding the tool in our headless runs, before the
changed tool runs. Note that these runs show name-keyed dispatch, not what the
user saw. Goose's dialog, for example, shows the tool name, the call's arguments
and ``Always allow the tool call''. It does not show the schema. That is, the stored name-keyed approval lets the changed tool
through. No host checks arguments against any schema either: in Codex CLI's
list-changed runs the model was still shown the old schema, yet the host forwarded
the \texttt{path} argument and the server read the canary. Our mock model sends scripted arguments whatever schema it sees, so
these runs show what a host does with such a call, not how often a real model
would make one.

A name-keyed client simply holds whatever the user approved, so we measure each
change against that stored definition; the stored-grant figures below are the
exposure for clients that keep such a grant.

\subsection{Definitions}

Three input schemas of one tool matter, and we name them throughout. The
\emph{granted} schema $\sigma_{\mathit{grant}}$ is the one a client stored when the
user last approved the tool. The \emph{previous} schema $\sigma_{\mathit{prev}}$ is
the one served just before a change, and the \emph{current} schema
$\sigma_{\mathit{cur}}$ is the one served after it. The granted and previous schemas
coincide only if the user approved every change since the grant. For a schema
$\sigma$, let $A(\sigma)$ be the set of argument objects that $\sigma$ accepts.

\begin{definition}[Grant]
A grant is a client-side record that permits calls to a tool without asking the
user again. It is \emph{name-keyed} if the client looks it up by a stable routing
identity without binding the definition. That is, the key is the tool name,
possibly together with the server. It is \emph{definition-bound} if it also fixes
the approved definition.
\end{definition}

\begin{definition}[Consent staleness]
\label{def:staleness}
A change from $\sigma_0$ to $\sigma_1$ exhibits consent staleness if
$A(\sigma_1) \setminus A(\sigma_0) \neq \emptyset$. A \emph{witness} is a concrete
argument object in this set.
\end{definition}

Intuitively, a witness is a call that the later schema accepts and the earlier
schema rejects, and it proves that the change widened the tool. With
$\sigma_0=\sigma_{\mathit{grant}}$, a witness is input that the approved definition rejects. With
$\sigma_0=\sigma_{\mathit{prev}}$, it shows only that this one change widened the
tool, and we call it an \emph{adjacent} witness. The definition is directional.
A change that only rejects old input is a tightening; it may break calls, but it
does not enlarge what a grant authorizes.

We also use three simpler terms. A tool name is \emph{reused} if the server
removes it and later serves it again with a different definition, and a
\emph{replay} returns a server to a tool set it had served before. A tool shows
\emph{semantic drift} if its description or output schema changes while its
input schema does not. Semantic drift enlarges nothing in $A(\sigma)$, but the
description is part of what the model reads, so a change in prose can still
change how the tool is used.

\subsection{Threat Model}

A user approves some of a server's tools, and the approval is the user's check
on what the agent may direct the server to do. The server is honest but changes:
a new release can change any field of a descriptor, remove a name and bring it
back, or serve an earlier tool set again. It cannot modify the client or forge an
approval. The adversary steers the agent, e.g., through instructions injected
into a document, a web page or a tool's output~\cite{r2603_22489}. It controls
neither the server nor the user's credentials, and it cannot reach the
resources behind the server on its own. The violation we study is a call that
the user never approved, which the agent makes because it was steered and which
the stale approval lets through. When the server acts with the user's delegated
credential, such a call directs that credential at resources the approval never
covered. A malicious or compromised server is a weaker case for this argument.
It can misuse its own privileges without any call. A stale approval still
breaks consent there, but we do not claim that it guards a boundary. Most
changes in our data are ordinary releases, and we do not claim otherwise.

We leave two problems out of scope. First, a server can change what a tool does
without changing its definition, which prior work calls semantic drift behind a
stable contract~\cite{r2610_33108} or schema-epoch drift~\cite{r2609_35088}. No
measurement of served definitions can see this, and neither can any design we
evaluate. ProbeID~\cite{r2610_33633} addresses this case by comparing a tool's
responses to probes with an admission reference. It complements our work. Second, a malicious value can stay inside the approved shape, such as
a path traversal in a free-form string; this is a problem of input validation,
not of stale authority.

%======================================================================
\section{Data and Method}
\label{sec:data}

\subsection{Data}

We use the HISTOR snapshot of 20 October 2026, released under CC-BY-4.0 and
archived at \texttt{doi:10.5281/zenodo.23512760}~\cite{histor}. HISTOR calls
\texttt{tools/list} on every remote server in the official MCP registry once a
day, and on npm and PyPI MCP packages once per published version. It records
each tool set by digest and logs every change observed between 24 September and
20 October 2026. We verified every file against the snapshot's manifest. The
curator first reported several facts we rely on, among them the 200 replays and
the concentration of digit-only description edits, and we claim none of them.

We call a recorded change \emph{resolvable} if both its old and new tool sets
are in the snapshot, and Table~\ref{tab:pop} gives the populations. All 1,919
other changes are names-only records that lack a digest on at least one side. We
report rates over all resolvable changes, because a client actually sees all of
them, even though an adjacent witness can only occur where some input schema
changed. Most resolvable changes, 16,436 of them, modify tools in place without adding or
removing any. The remote cohort is probed daily and supplies 90.4\% of the 23,821 recorded
changes, whereas a package changes only when a new version is published.

\begin{table}[t]
\caption{Populations. Every rate in this paper is a share of one of these rows,
or of a narrower set that the text names. We never turn a tool-level count into
a change-level rate. Of the servers with a recorded change, 132 are delisted; the
snapshot's own count of servers that changed omits them.}
\label{tab:pop}
\small
\begin{tabular}{@{}lr@{}}
\toprule
Population & Size \\
\midrule
Recorded changes (9,472 servers) & 23,821 \\
\quad Resolvable (both tool sets; 9,012 servers) & 21,902 \\
\quad\quad Modified-pair (${\ge}1$ tool changed in place) & 19,572 \\
\quad\quad\quad Input-changed (${\ge}1$ input schema changed) & 10,790 \\
\midrule
Modified tool pairs (tool level) & 157,663 \\
\quad with a changed input schema & 105,324 \\
\bottomrule
\end{tabular}
\end{table}

\subsection{Finding Witnesses}
\label{sec:census}

For every tool whose input schema changed, we search for a witness. We generate
candidate argument objects from both schemas and check each one against both
with a JSON Schema validator; a candidate that the later schema accepts and the
earlier schema rejects is a witness. Because every count we report rests on such
an object, we count no false positives with respect to the validator. We can
miss witnesses, however, and thus every count of changes with a witness is a
lower bound. Shares of subtypes among the witnessed changes are not bounds.

We keep the candidates simple. We first build a starting object that the new
schema accepts, one that the old schema accepts, and one that both accept. For
each required property, we take the first candidate value (a constant, an
enumeration member, a default or example, or a value inside the declared bounds)
that the validator accepts at that property. From each starting object, we vary
one top-level property at a time over its enumeration members, constants,
boundary values, and one value that breaks each constraint. We also add an
undeclared key, drop required properties, and try the empty object. When a
schema couples properties at its root, e.g., through \texttt{anyOf} or
\texttt{dependentRequired}, and no witness has been found, we also vary pairs of
properties together. In total we search 105,324 tool pairs and evaluate 2,589,400 candidates. We
use \texttt{jsonschema}, version 4.26.0, which honours a declared dialect, and
we configure it to treat an undeclared schema as 2020-12 and never to fetch a
remote reference.

The validated starting objects and the joint variation matter. Without them, the
search misses simple cases, e.g., two required integers with \texttt{minimum} 10
next to an expanded enumeration. With them, the adjacent count rises from the
5,056 changes that the plain probe set witnesses to 5,311, and every number in this paper
uses the full search. For 2,266 of the 105,324 tool pairs (2.2\%), we could not build a starting
object that the new schema accepts, and there our search finds a witness only by
chance. This share is 1.9\% for remote and 5.9\% for package pairs. We check the search with a
ground-truth suite of schema pairs with known differences, this case among
them. The suite also records two kinds of widening that we
do not find: widening inside nested objects, and in values that only a pattern
determines. We give the details, and the cross-checks we ran against an
independent implementation, in Appendix~\ref{app:census}.

\subsection{Replaying a Stored Grant}
\label{sec:replay}

A name-keyed client keeps whatever the user approved, possibly many changes
earlier. We therefore replay each server's changes in order and track the grant
that such a client would hold. We model a client that records a tool when it first
sees it, never updates the record when the tool changes, and keeps the record
when the name disappears and returns. At each change, we compare every tool that
the change modifies or reintroduces with its stored grant. Taking the retained
input schema as the ceiling of what the user authorized is our modelling
assumption. Approval dialogs show a tool name and a call, not a schema, and the
hosts we ran check no argument against any schema. The census is thus the
exposure a host would have if it recorded and enforced the approved schema. It is not a count of
users whose consent was violated.

Two rules complete the model. First, every tool in the first tool set we observe
for a server counts as approved, and that set may appear on either side of a
recorded change. Second, when an observed tool set differs from the last one the
replay knows, we assume that the client lived through the unobserved changes. We
then re-synchronize the grants to the observed set and count nothing. This
happens 9 times.

We stress that this is a model, not a measurement of any one client. Our audit
shows what clients key a grant on, not how each refreshes or expires it, so the
figures below are exposure under the modeled retention.

%======================================================================
\section{Measuring Stale Approvals}
\label{sec:measure}

We answer four questions in turn: how often a stored approval goes stale, what
kind of widening it is, whether it comes from a few servers, and which changes
no schema check can see.

\subsection{How Often Does a Stored Approval Go Stale?}
\label{sec:lifetime}

We first ask how often a name-keyed client holds an approval that no longer
matches what the server accepts. The answer is often. \textbf{Against the stored grant, 6,306 of the 21,902 resolvable changes
(28.8\%) have a witness.} In each of these changes, some tool now accepts an
argument that the stored definition rejected. Table~\ref{tab:stale}
shows that the rate is similar in both cohorts.

\begin{table}[t]
\caption{Changes with a witness, by what the current definition is compared
with. A change has a witness against the stored grant more often than a
version-to-version comparison suggests, in both cohorts.}
\label{tab:stale}
\small
\begin{tabular}{@{}lrrrr@{}}
\toprule
 & \multicolumn{2}{c}{Against stored grant} & \multicolumn{2}{c}{Against previous} \\
Cohort & Changes & \% & Changes & \% \\
\midrule
Remote (19,768) & 5,632 & 28.5 & 4,690 & 23.7 \\
Package (2,134) & 674 & 31.6 & 621 & 29.1 \\
\midrule
All (21,902) & 6,306 & 28.8 & 5,311 & 24.2 \\
\bottomrule
\end{tabular}
\end{table}

Comparing each definition only with the previous one answers a narrower
question, namely whether this particular change widened the tool, and we find
5,311 such changes (24.2\%). Almost all of them also have a witness against the stored
grant. In only 42 changes does an adjacent witness disappear against the stored grant,
e.g., when a tool was narrowed and later widened back. In the other direction,
1,037 changes have a witness against the stored grant but no adjacent witness.

We do not read these 1,037 as widening that accumulated over several changes, because our
data do not show that. In 479 of them, every witness is on a tool whose input
schema did not change in that event; that is, a description or output edit
exposed a grant that was already stale. In 8, the witness is on a returning name. In
the remaining 550, the input schema changed but our search found no adjacent witness,
which is consistent with cumulative change but does not prove it, since the
search is incomplete.

A change with a witness is not always the moment a grant goes stale. In 4,889
of the 6,306 changes, some tool shows a witness against its stored grant for the first
time. In the other 1,417, every tool with a witness was already stale against the same
grant, so the change is a repeat observation. We count events, so the percentage is a share of changes, not of users.

Our two modeling rules matter little: other choices for the first grant and for
missing observations give 6,302 and 6,297.

\emph{Takeaway.} We find a witness against the retained name-keyed grant in more
than a quarter of tool changes, and a version-to-version view understates this.

\subsection{What Kind of Widening Is It?}
\label{sec:consent}

We next ask what kind of widening a witness shows. A witness can widen a tool in
two ways. For a witness $x$, we remove every key
that the earlier schema never declares. If the earlier schema then accepts what
remains, the only obstacle was a parameter that did not exist before, and we
call $x$ a \emph{new-parameter} witness. Otherwise, the earlier schema rejected
some value, omission or declared key that the later schema accepts, and we call
$x$ an \emph{existing-input} witness. Intuitively, an existing-input witness
loosens an input the user already saw, e.g., a new enumeration member or a
required property that became optional. We count a change as existing-input if
we found at least one such witness for it.

\begin{table}[t]
\caption{Changes with a witness, by kind. Against the previous definition, most
widening only adds a declared parameter. Among the changes seen only against the stored
grant, most loosen an input the tool already had.}
\label{tab:kind}
\small
\begin{tabular}{@{}lrrr@{}}
\toprule
 & Against & Against & Only against \\
Kind & previous & stored grant & stored grant \\
\midrule
Existing input loosened & 1,922 & 2,679 & 706 \\
Schema opened & 18 & 37 & 20 \\
New declared parameter & 3,371 & 3,590 & 311 \\
\midrule
All & 5,311 & 6,306 & 1,037 \\
\bottomrule
\end{tabular}
\end{table}

We give the split in Table~\ref{tab:kind}. Against the previous definition, 1,922
of the 21,902 resolvable changes (8.8\%) loosen an existing input, and 3,371 (15.4\%) only add a
declared parameter. In the latter, the earlier schema rejected each witness only
because it set \addl{} to false. A third, small class is a schema opened to
undeclared keys, e.g., \addl{} changing from false to open. We do not count it
as a new parameter, since it loosens a constraint the user saw; it covers 18 changes.
Our label describes the witnesses we found, not every way in which a change
widens. The split shifts when we compare with the stored grant:
of the 1,037 changes seen only there, 706 loosen an existing input.

We keep new optional parameters in every count. The definition of consent
staleness does not exclude them, since the tool now accepts input the user never
saw. Note that the host runs of Section~\ref{sec:clients} use exactly such a change, which
turns a read-only tool into a file reader.

Not every widening matters for security. We therefore labelled a stratified
random sample of 313 changes, drawn from the 6,348 changes with a witness against either
reference, with the largest publisher as its own stratum. The unit we label is
one widened tool against one reference, and a change counts as security-relevant
for a population if any of its tools widened against that population's reference
is relevant. The sampled changes give 2,291 tool--reference items over 1,264 distinct pairs of
change and tool, and 1,122 distinct renderings to label. We
fixed a rubric before labelling. It asks whether the widened part names a file, a
network destination, code to run, credentials, or a person or recipient. It also
asks whether the part has a write or payment effect, or loosens an input that
already selects such a target. It fixes boundary cases as well: a filter on a
public read, or a value the description says has no effect, is benign.

\paragraph{AI use and label review.} AI assistants helped find related work,
refine the experimental design, implement the analysis and replay scripts, and
write the manuscript. The schema-widening measurement uses schema validation,
not the labels below.

Two language models applied the same rubric independently to each rendering
(recorded model identifiers: \texttt{claude-opus-5-5} and \texttt{gpt-6.1-sol}).
A third model (\texttt{gemini-3.1-pro-preview}) adjudicated the 148 disagreements
among the 1,122 renderings. It saw the two annotations in random order without
knowing which model wrote either one. The runs used default decoding settings. All
labels used in the reported estimates came from these models. The annotators agreed on whether a
rendering is relevant for 91.4\% of the 1,122 ($\kappa=0.82$), and on the exact label for
86.8\% ($\kappa=0.81$). Their disagreements run mostly one way: in 78 of the 97
renderings where they differ on relevance, annotator B says relevant and A does not.
The adjudicator sided with A on 39 of them.
Separately, an author reviewed AI-proposed judgments and reasons for summaries
of 60 sampled items. The author saw the proposed judgments during this review.
This was an AI-assisted check of summaries, not independent labeling of the
original renderings. It did not change the labels or estimates. We interpret
those estimates as model-based indications of security relevance, not as
established impact.
Table~\ref{tab:sec} gives the estimate under each annotator, the adjudicated
labels, and a lenient rule; we keep undecidable items apart.

\begin{table}[t]
\caption{Model-based estimate of the share (\%) of each population whose widening is
security-relevant, by the labels used (stratified, domain-aware). The interval,
for the adjudicated labels, is a normal-approximation interval of nominal 95\% coverage with
adjusted, finite-population stratum variances; it concerns sampling only. Lenient counts an item as relevant if either
annotator does. Undecidable is the adjudicated share with no
relevant and some undecidable item. Populations: 6,306 stale-grant and 5,311 adjacent changes, 3,989 and 2,994 without the
largest publisher.}
\label{tab:sec}
\small
\begin{tabular}{@{}lrrrrr@{}}
\toprule
Population & Adjudicated & A & B & Lenient & Undec. \\
\midrule
Stale grant & 57.6 [51, 64] & 56.5 & 61.6 & 63.1 & 3.8 \\
\quad w/o largest publ. & 32.9 [26, 40] & 31.3 & 39.2 & 41.6 & 6.1 \\
Adjacent & 60.5 [53, 68] & 61.0 & 64.1 & 65.4 & 4.8 \\
\quad w/o largest publ. & 30.0 [22, 38] & 30.8 & 36.3 & 38.7 & 8.5 \\
\bottomrule
\end{tabular}
\end{table}

The largest publisher dominates the estimate. We find that each of its 2,317 changes adds a
\texttt{website} parameter. Its description, the same in every one of them, says
that the tool checks the site's \texttt{robots.txt}, \texttt{llms.txt} and
pages, i.e., that the server fetches a URL the caller supplies. Under our rubric
this is a new network destination, so these changes count as relevant. Without
this publisher, the model-based estimate for stale-grant changes ranges from 31.3\% to 41.6\%,
depending on the annotator and the aggregation rule. The benign ones are mostly
new filters on public reads, new
enumeration values that select data to read, or omitted fields that add no
access. 
\emph{Takeaway.} Most adjacent widening adds a parameter. Outside one publisher,
model-based estimates of the share that plausibly expands a tool's reach range
from 31\% to 42\%.

\subsection{Is It a Few Servers?}
\label{sec:concentration}

We then ask whether the widening comes from a few servers, since a rate over
registry entries can be inflated by a few noisy endpoints. We group the widening changes by registry entry, by publisher namespace
(the server name before the first slash, or the package name), and by serving
host, and we give the result in Table~\ref{tab:conc}.

\begin{table}[t]
\caption{Where widening comes from. One publisher contributes more than two
fifths of the adjacent widening changes, but widening remains common without it, and the
existing-input count does not change when we exclude it. Shares in the upper part are over
the 5,311 adjacent widening changes; rates in the lower part are over the
resolvable changes that remain after each exclusion.}
\label{tab:conc}
\small
\begin{tabular}{@{}lrr@{}}
\toprule
\multicolumn{3}{@{}l}{\emph{Share of adjacent widening changes}} \\
Largest publisher namespace & 2,317 & 43.6\% \\
Ten largest publisher namespaces & 2,657 & 50.0\% \\
Ten most affected registry entries & 126 & 2.4\% \\
The 42 most affected of 4,231 entries & 335 & 6.3\% \\
\midrule
\multicolumn{3}{@{}l}{\emph{Rate after excluding publishers}} \\
 & Excl.\ largest & Excl.\ ten largest \\
Resolvable changes left & 19,585 & 18,884 \\
Witness against stored grant & 20.4\% & 18.9\% \\
Witness against previous & 15.3\% & 14.1\% \\
\quad existing input loosened & 9.8\% & 9.3\% \\
\bottomrule
\end{tabular}
\end{table}

One namespace contributes 2,317 adjacent widening changes, 43.6\% of them. It has 2,317
registry entries with a resolvable change, all served by one host, and all of
its changes were observed on 24 September 2026. In each of them, no tool is
added or removed, and each modified tool gains exactly one new root property,
named \texttt{website}, under a closed schema. We read this as one template edit
copied across the namespace; the data show the shared date, host and added
property, but not the edit itself. We found no existing-input witness for any
of these changes.

Without this publisher, 19,585 resolvable changes remain, and \textbf{3,989 of them (20.4\%) still
have a witness against the stored grant}. All 1,922 existing-input changes also remain, since none of
them came from it.

Excluding publishers, however, is not the same as counting each shared edit
once, so we also count in other units. Counting each distinct pair of
old and new tool lists once, 28.8\% of the 21,123 transitions have a witness against the stored
grant. Counting each serving host on each date once collapses the template edit
above into a single cluster. Even so, 25.3\% of the 14,651 host-date clusters contain a
change with a witness against the stored grant. Counting each server once,
4,212 of the 9,012 servers with a resolvable change (46.7\%) have such a change, fewer than the
4,231 of Table~\ref{tab:conc}: 20 servers have adjacent witnesses only where a tool widens back within its stored grant. Weighting
every server equally, the mean share of a server's changes with such a witness is
40.4\%; servers with few changes thus have a larger share of such changes.

The first date of the log carries 2,949 resolvable changes, against a median of 793.5 on later dates,
and may absorb changes made before the window. We therefore drop it. Then 18,953 resolvable changes remain.
Of these, 3,908 (20.6\%) have a witness against the stored grant, and 2,913 (15.4\%) against the previous definition.

\emph{Takeaway.} Widening is concentrated in one publisher's single-date change,
but we find that it does not depend on it, and it stays common in every unit we
count.

\subsection{What Can No Schema Check See?}
\label{sec:drift}

Finally, we ask which changes no schema check can see. Some changes enlarge
nothing in $A(\sigma)$ but still change what the user approved. Of the 157,663 modified tool pairs in our data, 52,339 (33.2\%) change the description or the output
schema while the input schema stays the same. At the change level, 8,782 of the
21,902 resolvable changes (40.1\%) modify tools without changing any input schema. A
description that tells the model to prefer this tool, or to pass a particular
value, is invisible to any check of the input schema.

Names also come back. Over the whole log, a removed name returns 761 times, counting each tool's
return once. In 170 of these a tool set is missing, so we can compare the descriptor before
removal with the one after return in 591. Of these, 135 bring a changed definition, all of them on remote
servers. In 92 of these, the description or output schema changes but the input schema
does not. A grant that survives
removal would re-admit all of them without a prompt. Within resolvable changes, a name-keyed client re-admits
591 returning tools, as many as the comparable returns above; they fall in 81 change events; Section~\ref{sec:decisions} counts these events.

Much of the description churn, however, is noise, as we show next. Of the 41,087 tool pairs that
change only the description, 14,190 (34.5\%) are \emph{digit-only}, i.e., the two
descriptions are equal once every digit is replaced by \texttt{\#}, as with a
counter written into prose. At the change level, 2,936 resolvable changes have
digit-only edits as their only effect, and one publisher made 2,493 of them
(84.9\%). We also checked the tool level. Without that publisher, 1,672 of the remaining 28,207
description-only tool pairs (5.9\%) are digit-only.

\emph{Takeaway.} We see that a third of modified tool pairs change only in prose or
output, which no schema check can see.

%======================================================================
\section{Defenses}
\label{sec:designs}

\paragraph{Existing defenses.} We searched papers from the last year, arXiv
preprints from the last six months, open-source tools and products, by mechanism:
tool pinning, rug-pull detection, gateways and proxies, call-policy engines,
signed definitions and schema enforcement. Of 102 candidates, 29 address a changed
definition behind an approval or check calls against an approved specification.
Of these 29, we replayed 16, every one whose code we could build and drive offline.
10 have no public code, and 3 need a full deployment or a native component that we could
not build. We also replayed Progent, which addresses the problem in part, so
17 existing defenses run in all. Each runs through its own functions at a pinned
commit. A thin adapter feeds each server's lists in order, and the scorer
replays each defense's own approval rules (Section~\ref{sec:decisions}). Others, e.g., MCP Guardian, Docker's MCP
gateway and the MCP registry, do not detect definition changes at all. The
artifact lists every candidate we found, with its reason. Hosts keep no such check
either: among the nine we audited, only LibreChat ties a remembered approval to a
digest of the definition.

We also evaluate design points of our own, labelled as such. \emph{Hash pinning}
stores a digest of each approved definition and asks about every tool whose
digest moves. We hash the four recorded fields. Since digit-only edits are
common (Section~\ref{sec:drift}), we also use a lossy variant that masks digits in
descriptions.

\paragraph{The envelope.} The client stores the approved input schema with the
grant, enforces it on every call, and asks only about a tool that has no grant.
The idea is capability attenuation: Macaroons embed caveats that narrow what a
credential permits~\cite{macaroons}, and ToolContractGate and Progent implement
close variants (Section~\ref{sec:related}). We do not present the envelope as a
new mechanism; it is the policy whose triggers and misses we measure. We assume
that the client still shows the model the current definition while it filters
calls against the grant. Where the two disagree, calls fail either way.

We can read enforcement in two ways, which guarantee different things, and we
define both.

\begin{definition}[Literal and closed envelopes]
Let $\sigma_{\mathit{grant}}$ be the granted input schema of a tool. A client
enforces the \emph{literal} envelope $L$ if it sends an argument object $x$ only
when $x \in A(\sigma_{\mathit{grant}})$. It enforces the \emph{closed} envelope $C$
if it sends $x$ only when $x \in A(\sigma_{\mathit{grant}})$ and every top-level
key of $x$ is declared by $\sigma_{\mathit{grant}}$. A key is declared if it appears in the \texttt{properties} of
$\sigma_{\mathit{grant}}$, or of any branch of a root-level \texttt{allOf}, \texttt{anyOf}, or
\texttt{oneOf} (recursively, following each same-document \texttt{\$ref} one
reference at a time, through objects and arrays, with no depth limit; under
2019-09 and 2020-12 a node with a \texttt{\$ref} contributes its own keywords
as well as its target's, under Drafts~4--7 only its target's), or matches a
\texttt{patternProperties} expression in the same places.
\end{definition}

\begin{proposition}
Under either envelope, no consent-staleness witness of $\sigma_{\mathit{grant}}$
against $\sigma_{\mathit{cur}}$ is ever sent.
\end{proposition}

\begin{proof}
Such a witness $x$ satisfies $x \notin A(\sigma_{\mathit{grant}})$. Both $L$ and
$C$ send only objects in $A(\sigma_{\mathit{grant}})$, so neither sends $x$.
\end{proof}

That is, the envelope never sends an argument object outside the acceptance set
of the approved schema. This restricts shape only. It does not mean that
the user saw every value. Note that the proposition is about the granted schema. An adjacent witness can lie inside the
grant if the server narrowed the tool after the approval and widened it again,
and the envelope then sends it. This is right if the user's approval still
stands, i.e., if the narrowing was not meant as a revocation. Closing a schema by
setting \addl{} to false at its root is wrong, because \addl{} sees only the
\texttt{properties} of its own subschema; $C$ therefore collects declared names
from composition branches. In the rest of the paper, \emph{envelope} means $C$,
and we report $L$ beside it.

\paragraph{All-fail tests.} An envelope can make a tool unusable, and we detect
this with three structural tests. Let $\mathit{REQ}(\sigma)$ be the names that every
object $\sigma$ accepts must carry. The first test fires if the policy refuses
some name in $\mathit{REQ}(\sigma_{\mathit{cur}})$, and the second fires if
$\sigma_{\mathit{cur}}$ is closed and forbids some name in
$\mathit{REQ}(\sigma_{\mathit{grant}})$. In other words, either the server now demands
a key that the grant never allowed, or the grant demands a key that the server
now forbids. The third fires if a property that both schemas require has value
domains that share no value: enumerations with no common member, disjoint types,
or disjoint numeric or length bounds. The tests are sound for a supported
fragment and report unknown otherwise. The fragment covers simple schemas with
no ignored keyword beside a root \texttt{\$ref}. It also covers shared required
properties without composition or references, which we compare by JSON Schema
equality under the declared dialect. A flag
is dropped if our search constructs a call that both sides accept. The flagged
counts are therefore lower bounds.

\paragraph{Ledger of our design points.} The census replays our designs against
an explicit grant state (Section~\ref{sec:replay}); each existing defense is
instead scored under its own rules (Section~\ref{sec:decisions}). A \emph{decision} is a
block or a prompt, and we count at most one per change. Each of our designs asks
about an added tool and grants its current definition, and a removed name loses
its grant. A pin's approval moves the grant of every tool it flags to the current
definition; the envelope never moves the grant of a changed tool. With
\emph{recovery}, when the all-fail tests flag a granted tool, we model the user
being asked again and that tool's grant moving to the current schema. We
evaluate every outcome against the grants held when the change arrives.

%======================================================================
\section{Evaluation: What Each Defense Triggers On and Misses}
\label{sec:eval}

We evaluate the defenses on the same 21,902 change events. We ask how often each
flags a change, what it lets through, what it breaks, and how long a grant should
live. We compute every result per change event from the recorded definitions; we
do not observe prompts shown to users, calls refused on a live host, or whether a
task succeeds. A count of flagged changes is therefore event-trigger incidence,
not a measure of how often a user is interrupted. It follows largely from a
defense's definition, so the empirical result is what each defense lets through
and breaks.

\subsection{How Do Existing Defenses Fare on Real Changes?}
\label{sec:decisions}

\begin{table*}[t]
\caption{Existing defenses replayed through their own code on the 21,902 resolvable changes, grouped by what each row tests, and our
design points. ETDI's call-time gate is left out as a compatibility failure (Section~\ref{sec:decisions}). The two component groups support no deployment conclusion. \emph{Run}: N, own mechanism; O, our
orchestration; R, a repair; H, an assumed operator or user response; I, a policy, contract or integration of ours. \emph{Flags}: changes
with a tool (or the whole list) held for a decision (g) or warned about (w), \% of 21,902. \emph{Refused}: changes with a tool refused
without an approval path, \% of 21,902. \emph{Benign}: of the shared benign probes, one per change, valid under the stored grant and the current schema (21,621 changes, less the row's
error records and unevaluable probes), the \% refused while held / still refused after review, a list-level block that persists after review included.
\emph{Unasked}: stored-grant widening changes whose witness reaches the server unheld, unwarned and outside the currently active
approved definition, a later approval replacing an earlier one (\% of 6,306; a lower bound). \emph{Warned}: the witness tool is only
warned about; a warning means the defense's own report or log names the tool, not
a failed CI job, a delivered notification or a held call. The last three columns count changes whose tool concerned is neither held, warned about nor refused: a
description-only change beyond digits (of 7,957), a returning tool (of 81), and an envelope-incompatible tool (of 293).}
\label{tab:defenses}
\footnotesize
\setlength{\tabcolsep}{2.4pt}
\begin{tabular}{@{}llrrrrrrrr@{}}
\toprule
Defense & Run & Flags (\%) & Refused (\%) & Benign (\%) & Unasked & Warned & Description & Returning & Incompatible \\
\midrule
\multicolumn{10}{@{}l}{\emph{Shipped systems, default and stronger configurations}} \\
mcp-context-protector & NOH & 98.3\,g & 0.0 & 73.7/54.4 & 42 (0.7) & 0 & 48 & 29 & 2 \\
mcp-audit-proxy & NOH & 87.1\,w & 0.0 & 0.0/0.0 & 0 (0.0) & 4,875 & 0 & 60 & 16 \\
mcp-security-guard & NOH & 96.8\,w & 0.0 & 0.0/0.0 & 0 (0.0) & 4,877 & 0 & 0 & 16 \\
mcp-drift-detector & NOH & 99.9\,w & 0.0 & 0.0/0.0 & 0 (0.0) & 6,306 & 0 & 0 & 0 \\
RugSnare (observe) & NOH & 99.1\,w & 0.0 & 0.0/0.0 & 0 (0.0) & 4,874 & 0 & 57 & 0 \\
\quad enforce & NOH & 99.1\,g & 0.0 & 63.7/0.0 & 0 (0.0) & 0 & 0 & 57 & 0 \\
mcp-pin; node9-proxy & NOH & 100.0\,g & 0.0 & 100.0/0.0 & 0 (0.0) & 0 & 0 & 0 & 0 \\
mcp-surface-diff (breaking) & NOH & 95.4\,w & 0.0 & 0.0/0.0 & 223 (3.5) & 6,083 & 51 & 0 & 33 \\
\quad security level & NOH & 92.7\,w & 0.0 & 0.0/0.0 & 472 (7.5) & 5,834 & 0 & 0 & 36 \\
Pipelock (warn) & NO & 59.7\,w & 0.0 & 0.0/0.0 & 394 (6.2) & 5,912 & 6,836 & 65 & 31 \\
\quad block & NOH & 59.7\,g & 7.0 & 59.6/7.0 & 8 (0.1) & 0 & 3,732 & 51 & 14 \\
mcpproxy-go (scan) & NOH & 29.7\,g & 0.0 & 18.3/0.0 & 3,276 (52.0) & 0 & 6,884 & 73 & 80 \\
\quad manual & NOH & 98.4\,g & 0.0 & 63.1/0.0 & 0 (0.0) & 0 & 0 & 57 & 2 \\
mcp-hangar & NOH & 88.0\,g & 0.0 & 62.5/0.0 & 92 (1.5) & 0 & 279 & 77 & 6 \\
\quad withhold new tools & NOH & 99.2\,g & 0.0 & 63.7/0.0 & 0 (0.0) & 0 & 0 & 29 & 0 \\
CXBOM reference & NORH & 60.2\,g & 65.7 & 33.2/48.1 & 0 (0.0) & 0 & 0 & 24 & 0 \\
\midrule
\multicolumn{10}{@{}l}{\emph{Components, not complete systems (ablations)}} \\
MCP-Scan v0.4.5, local pinning only & NORH & 64.7\,w & 0.0 & 0.0/0.0 & 3,819 (60.6) & 2,487 & 0 & 62 & 96 \\
ETDI SDK, rug-pull check only & NOR & 91.8\,w & 0.0 & 0.0/0.0 & 0 (0.0) & 6,306 & 58 & 56 & 0 \\
Ramparts, LLM analysis off & NOH & 88.6\,w & 0.0 & 0.0/0.0 & 131 (2.1) & 6,175 & 0 & 74 & 16 \\
\midrule
\multicolumn{10}{@{}l}{\emph{Components under policies or contracts we wrote (our integrations)}} \\
Progent, fixed policy & NI & 0.0\,g & 38.4 & 0.0/5.7 & 4,246 (67.3) & 0 & 7,315 & 37 & 271 \\
\quad policy update per list & NIH & 66.2\,g & 0.0 & 17.9/0.0 & 3,876 (61.5) & 0 & 7,517 & 0 & 154 \\
ToolContractGate, boot check & NI & 0.0\,g & 38.4 & 0.0/5.7 & 0 (0.0) & 0 & 7,315 & 37 & 271 \\
\quad re-verify per list & NIH & 86.5\,g & 38.5 & 60.2/5.9 & 0 (0.0) & 0 & 0 & 0 & 0 \\
\midrule
\multicolumn{10}{@{}l}{\emph{Our design points}} \\
Hash pin & H & 99.3\,g & 0.0 & 63.8/0.0 & 0 (0.0) & 0 & 0 & 0 & 0 \\
Hash pin, digits masked & H & 85.9\,g & 0.0 & 53.2/0.0 & 0 (0.0) & 0 & 0 & 0 & 3 \\
Envelope $C$ & H & 23.2\,g & 0.0 & 0.2/0.5 & 0 (0.0) & 0 & 7,957 & 0 & 293 \\
Envelope $C$ + prompt, digits masked & H & 66.0\,g & 0.0 & 28.9/0.2 & 0 (0.0) & 0 & 0 & 0 & 78 \\
\quad prompt on full description text & H & 80.8\,g & 0.0 & 41.0/0.2 & 0 (0.0) & 0 & 0 & 0 & 75 \\
\bottomrule
\end{tabular}
\end{table*}
We give the result in Table~\ref{tab:defenses}. Each record states which tools the
defense holds, warns about, refuses without an approval path, and which the user
actually approves through the defense's own command. Per server, we keep each
tool's last approved definition; it moves only when that tool is approved, never
on a warning, a change the defense adopts on its own, a hold never approved, or an
approval that approves nothing. Note that \emph{Flags}
counts decision events per change, not prompts a user would see. The Benign
column uses one shared probe per change, an argument object that we construct
and validate against both the stored grant and the current schema; we score every
row on the same probes and leave the 281 changes without one out. All 330
validity checks pass, including hand-built histories with partial, failed and
no-op approvals run through each defense's own code.

We find that the defenses that hold a changed tool let almost no widened call
through, but they hold on most changes. mcp-pin and node9-proxy hold the whole
server on every change. CXBOM's reference proxy holds on 60.2\% and lets none through.
Its approval step, however, refuses tools whose text is not plain ASCII, and we
find that it refuses some tool on 65.7\% of changes with no way to approve it. mcp-context-protector holds
on 98.3\% and lets 42 witnesses through. Its review command approves nothing while
another tool of the server stays approved. This happens on 17,246 changes, so held
tools stay held. Of the shared benign probes, 73.7\% are refused while held and 54.4\% stay
refused after review. A hold here is not renewed consent. The Benign column shows
this cost for every row on the same probes.

Several defenses only warn (w): the call proceeds. We ran three of them as
component ablations. ETDI's SDK, with OAuth verification replaced by success
(a repair), only warns through its rug-pull check. Its call-time gate does not
work on converted MCP tools at all. They carry no OAuth provider, so the stored
and current providers never match. Re-approval does not clear this, and the gate
refuses all 21,621 benign probes. We thus report it as a compatibility failure, not a detector,
and leave it out of the comparison. Ramparts runs with its default features but
without its LLM analysis. Without the default features it misses 153 witnesses
rather than 131, and its content findings vary between runs. MCP-Scan's local pinning
covers descriptions alone, and we count \textbf{3,819} widened calls (60.6\%) reach the server with no
warning on their tool. Its content findings come from a remote service that we
could not run, and its default text output hides its warnings. mcp-surface-diff
prints every change but fails a CI job only at a threshold, on 6.6\% of the 21,902 changes by
default and 65.8\% at its security level, where the more frequent re-snapshots leave
later reports with fewer changes. We count the printed change as the warning;
223 and 472 witnesses, respectively, never appear in its report. For mcp-audit-proxy, mcp-security-guard and RugSnare's
observe mode, we model the operator running the defense's own approval command
after each warning (H). That is what lets later witnesses fall inside an
approval.

Defenses that adopt changes they judge clean flag less and let more through.
mcpproxy-go's default mode holds on 29.7\% of changes and lets \textbf{3,276} (52.0\%) of the
witnesses through. That is, it admits a new optional property that carries no
default or enumeration. It also checks calls against the admitted schema rather
than the approved one. Its manual mode lets none through. mcp-hangar holds only
the drifted tool but never pins a tool added after the first approval. It thus
lets 92 through, and none with its option to withhold new tools. Pipelock in block
mode drops any list with a drift or content finding and lets 8 witnesses through.
It refuses lists whose content finding no re-baseline can clear on 7.0\% of
changes, and it leaves 3,732 description changes unflagged. Its drift check alone lets
36 through. Note that Pipelock refuses lists, not calls. Its holds stand only
in a host that, like Goose, drops a server's tools when the list fails, and only
after the host re-lists (Appendix~\ref{app:intended}).

For the two policy engines, we wrote the policies and contracts. Progent's
checker constrains only the arguments its policy names, with no required or
closed argument set. Under a fixed policy written from
the approved schemas, it never asks and lets \textbf{4,246} witnesses (67.3\%) through.
We also regenerated its policy from every list, which is our integration and not
its task-conditioned workflow. It then holds on 66.2\% of changes and still lets 3,876
through. Leaving out the holds its solver raises only because it cannot prove two
identical restrictions contained, it holds on 32.6\% of changes. ToolContractGate as released verifies its approved
artifact once, at boot. It then refuses every witness it can evaluate and every call
to a tool added later, never asks, and leaves 7,315 description changes unflagged. Re-verifying
each list, again our integration, holds on 86.5\% and lets none through. Neither engine ran in
its intended workflow, so these rows measure each checker under our policies.

We now turn to our design points. Among the rows that hold anything, the
envelope holds the fewest changes, 23.2\%, and lets no witness through unasked. It
flags no description change, however, and it silently breaks the tools in the 293
incompatible change events. We add a prompt on description and output changes in
two forms. With digits masked, it holds on 66.0\% and flags every description-only change
beyond digits, but it misses 3,928 changes with a tool whose description changes only in digits,
e.g., an account number. Comparing the full text, it holds on 80.8\% and flags every
description-only change, digits included (0 of the 11,003 changes with such a change missed). Both let no witness through.
Of the other rows that do both, only CXBOM's proxy holds on fewer changes,
60.2\%, but it refuses 48.1\% of the benign probes for good; the nearest of the rest,
ToolContractGate re-verified per list, holds on 86.5\%. The full-text variant still leaves
75 incompatible change events unflagged, where its tools break silently.

Where the Run column marks it, the replay differs from deployment: no remote
services, MCP-Scan's last release with pinning, ETDI without OAuth, and
Pipelock's in-memory baseline kept across restarts. Two independent adapters each for RugSnare and mcp-pin agree on every
decision. We count errors and unevaluable witness calls apart, not as
allowed. No row has more than 27 error records or 7 unknown witness results.

\paragraph{Intended workflow.} We also ran two defenses live, as their authors
intend, in front of Goose and our test server: mcp-context-protector with its
wrapper and review command, and mcpproxy-go in manual mode with its review
command (Appendix~\ref{app:intended}). Each of the 10 cells ran twice. Both defenses held
the changed tool in 8 cells, all but the controls, and refused every benign call made
while holding. In 8 of the 8, the defense's own approval command succeeded and released
the gate. The widened argument reached the server in 0 of the 4 widened cells while
held, and in 4 after the approval. The replay adapter, run on the same histories,
agrees with the live outcome in 10 of the 10 cells. The live runs also show usability faults the
replay cannot see, e.g., mcp-context-protector's notice names a command that fails.
With two tools, one widened, mcp-context-protector's review command approved
nothing (``already trusted'') in 2 of 2 runs, as the replay's no-op predicts. Behind
Pipelock, Goose dropped the server's tools after the list error, but a change
without a notification reached the server in 2 of 2 runs.

The ordering of our design points holds in both cohorts, without the largest publisher, and on each of the 27 dates.

\subsection{What Does the Envelope Let Through?}
\label{sec:witness}

The envelope's silence does not mean that a widened argument is sent. We
replayed every adjacent witness against the envelope's grant at that change. In 5,194
changes, the closed envelope refuses the adjacent witness of every callable
widened tool, and in 80 the widened tools have no call in common with their grant. In
37, it forwards one because the witness lies inside the grant, i.e., the server narrowed
the tool after the approval and widened it again. Consider change 5713. The user
approved 10 values of an \texttt{issuer} parameter, and the server narrowed it to 7 and then widened
it to 12. The envelope forwards the 3 restored values and refuses the 2 new ones. Note that a
stateless comparison of adjacent definitions cannot do this. What the envelope does let
through is prose: 9,370 of its 16,819 silent changes (55.7\%) change a description beyond digits or an
output schema, so it does not defend against description-borne attacks.

\subsection{Where Do Enforcement and the Server Disagree?}
\label{sec:eval-limits}

The envelope's policy and the server's current schema can disagree in three
ways. The policy can refuse a call that the current schema accepts: a widening
witness under $L$, and under $C$ possibly a call with an undeclared key that both
accept. It can admit a call that the schema rejects, a \emph{server-rejected
call}. Or the two admit \emph{no common call}, and the tool is unusable under the
policy until its grant changes. Our data contain no calls, so Table~\ref{tab:cost} reports the
evidence in the schemas: a change is \emph{flagged} if the all-fail tests detect
no common call for some granted tool. Both counts are lower bounds.

\begin{table}[t]
\caption{Where enforcement and the new server disagree. Changes, and their share
of the 21,902 resolvable changes. Flagged rows are detected structural
incompatibilities (no common call); they are lower bounds, since the tests do not
decide every pair, and they do not prove that a call which used to work now fails.
Server-rejected rows are lower bounds, each backed by a constructed call that the
policy admits and the new schema rejects. Silent rows count changes that add no
tool, so the envelope never asks. Both kinds of evidence grow against the stored
grant.}
\label{tab:cost}
\small
\begin{tabular}{@{}lrr@{}}
\toprule
 & Closed ($C$) & Literal ($L$) \\
\midrule
Against previous, flagged all-fail & 188 (0.9\%) & 103 (0.5\%) \\
Against previous, server-rejected call & 1,052 (4.8\%) & 3,114 (14.2\%) \\
\quad of which silent & 722 & 2,114 \\
\midrule
Against stored grant, flagged all-fail & 293 (1.3\%) & 163 (0.7\%) \\
Against stored grant, server-rejected call & 1,634 (7.5\%) & 6,470 (29.5\%) \\
\quad of which silent & 1,198 & 5,279 \\
\bottomrule
\end{tabular}
\end{table}

Against the previous schema, the tests flag 188 changes under $C$ and 103 under $L$. The
envelope, however, enforces the stored grant, which can be older. Against it,
the tests flag \textbf{293 changes (1.3\%)} under
$C$ and 163 (0.7\%) under $L$. These are lower bounds on detected incompatible change events, not counts of
tools that newly stop working. In 2, every flagged grant was already unusable under $C$;
191 are first detections and 102 repeats. For 250 changes our search also
found a call that the grant policy admits on a flagged tool, for 10 a failing call only on
another tool, and for 33 neither. Server-rejected calls are more common, on 1,634 changes
(7.5\%) under $C$ and 6,470 (29.5\%) under $L$. Such a call does not mean that a call valid under
the new schema is refused; removing an optional property creates one.

\paragraph{A bounded host check.} We also placed a small stdio proxy that enforces
$L$ between Goose and our test server (Table~\ref{tab:hosts}, last column). It refuses the
widened call, including the benign \texttt{limit} call, forwards old-shape calls,
and lets a description change pass unseen. After the rename it records a
re-approval request, which our harness grants without asking anyone, so this shows
the recovery plumbing, not a consent interaction. Each check adds less than a
millisecond.

\subsection{How Long Should a Grant Live?}

A grant can end when its tool disappears (revoke-on-removal), or it can survive
the absence and apply to whatever returns (persist). We use revoke-on-removal. Under persist, the envelope asks on 5,022 changes instead of 5,083.
However, compared with the definition first approved, not the one served before
removal as in Section~\ref{sec:drift}, 59 return events bring a changed input schema and 119 a
changed description or output schema, all admitted without a prompt. The returns are few and look more like flapping than reuse;
thus we suggest, rather than conclude, that a grant should end with its tool.

\emph{Takeaway for client builders.} Pinning flags almost every change. The
envelope triggers only on an added tool and keeps widened arguments from the
server, but it is blind to prose.
On at least 1.3\% of changes the closed policy and the current schema admit no
common call (0.7\% for the literal one). Such a tool is unusable under the policy until
its grant changes; only the recovery variant asks the user. These are change
events: 2 were unusable before the change, and 102 repeat an earlier detection.

%======================================================================
\section{Discussion}
\label{sec:discussion}

\paragraph{What the protocol could change.} A tool has no identity beyond its
name, and the specification defines no per-tool version~\cite{mcpspec}. A client
can key a grant on the name and a digest it computes itself over what it showed
the user. Note that a content digest
prevents neither rollback nor freeze attacks~\cite{tuf}. We see a tool's \texttt{\$schema} keyword change in 109 changes, so requiring
servers to declare it would remove an ambiguity.

\paragraph{What a client author can consider.} We suggest, without an operational
evaluation, storing the approved input schema with the grant, enforcing it on
each call, ending a grant when its tool disappears, and surfacing description
changes some other way. Refusing undeclared keys only at the root makes 36 of the 131,457
distinct input schemas unusable; we find 35 when declared names come from composition branches.

%======================================================================
\section{Related Work}
\label{sec:related}

\paragraph{Binding an approval to what was approved.}
ETDI~\cite{r2506_01333} proposes immutable, versioned tool definitions; its
verification asks again when a definition changes and leaves older versions to
policy, and our literal pin is the strict form of this component. Jamshidi et
al.~\cite{r2512_06556} formalize rug pulls and propose descriptor integrity
checks. ToolContractGate~\cite{r2610_33108} binds requests for OpenAPI-derived
tools to a versioned contract and checks each request on a synthetic benchmark
of 45 cases, which makes it the closest design to the envelope. Section~\ref{sec:decisions} replays these and the open-source pinning gateways. Kim and
Kang~\cite{r2609_35088} name schema-epoch drift, in which an unchanged call
acquires a different effect. Kodathala et al.~\cite{r2610_21063} bind step-up
approvals to an effect descriptor. Wang~\cite{r2609_38983} systematizes how
harnesses execute something other than the approved action, and Zhang et
al.~\cite{r2609_28586} show that an approval record can omit transitive effects.
Zhang et al.~\cite{r2609_33910} compare fresh with accumulated authorization and
show residual authority being replayed, and PORTICO~\cite{r2606_22504} revokes
capabilities when their episode closes. We do not claim the problem; we measure how
often the object behind an approval moves, and what each binding misses.

\paragraph{Remembered checks, names, and compatibility.}
Saltzer and Schroeder ask that remembered results of authority checks be
examined skeptically and updated when authority changes~\cite{saltzer75}; a
stored tool approval is such a result. Bishop and Dilger study flaws in which a
name's binding to an object changes between references~\cite{bishop96}. The
confused deputy~\cite{hardy88} shows why naming an object and holding authority
over it should not be separated. Liskov and Wing~\cite{liskov94} show that
compatible signatures do not guarantee behavioral subtyping.

\paragraph{Attenuation and least privilege.}
The envelope applies capability attenuation to a tool's input schema, as do
Macaroons~\cite{macaroons} and agent work on capability budgets~\cite{r2605_26542},
monotone privilege~\cite{r2609_06500} and attenuable
capabilities~\cite{r2610_16005}. ACLE-MCP~\cite{r2609_02690} binds short-lived
leases to an expected workload. Progent~\cite{r2504_11703} (v3) writes privilege rules
in JSON Schema and decides with a solver whether an update expands them. Zhou~\cite{r2603_14332} invalidates credentials when an
agent's capabilities change, and Zhang and Zhang~\cite{r2607_23586} fix an effect
ceiling at grant time. MiniScope~\cite{r2512_11147},
AgentSentry~\cite{r2510_26212}, ToolFence~\cite{r2609_37196}, Zheng et
al.~\cite{r2609_14631} and RATION~\cite{r2610_24311} scope what a call may do.
None of them measures how often the definition behind an approval changes.

\paragraph{Logs and measurement.}
Certificate Transparency logs certificates for public
audit~\cite{rfc6962,rfc9162}, postcertificates extend such logs to
revocation~\cite{r2203_02280}, and HISTOR applies the idea to MCP~\cite{histor}.
Seddik~\cite{r2610_11169} shows that copied agent skills rarely follow fixes,
and SMCP~\cite{r2602_01129} adds identity and audit to MCP.
Kraishan~\cite{r2609_14119} reports that 51.1\% of multi-version registry servers
changed what they advertise and 40.6\% did so silently. Bharti~\cite{r2608_00997}
replays registry observations without served input schemas, and
Padilla~\cite{r2608_00150} re-lists a server's tools to detect a rug pull. Hasan et al.~\cite{r2506_13538},
MCPZoo~\cite{r2607_11086}, Sohail~\cite{r2609_19100} and Huang et
al.~\cite{r2603_21641} study server health, runnability, hosting and privileges.
What we add is a measurement anchored to a stored grant.

\paragraph{Agent authorization and description-borne attacks.}
Surveys and position papers cover agent permissions and security
principles~\cite{r2512_06914,r2609_15906,r2505_24019,r2603_12230,r2504_08623}.
Per-action authorization does not compose~\cite{r2610_27620}, and MCP SDKs lack
per-tool authorization~\cite{r2609_22573}. Tool poisoning has been benchmarked and spread across
tools~\cite{r2508_14925,r2601_07395,r2606_27027}, servers can steer tool
selection~\cite{r2505_11154}, and defenses detect poisoning~\cite{r2508_20412} or audit
payloads against baselines~\cite{r2608_23763}. Rug pulls have been evaluated end to
end~\cite{r2506_02040}, clients threat-modeled~\cite{r2603_22489}, and payloads
concealed or fragmented~\cite{r2607_05744,r2609_18217}. The envelope cannot see these
description-borne attacks.

%======================================================================
\section{Limitations}
\label{sec:limits}

Our search varies top-level properties only, alone or in pairs, not nested
objects, composition branches or references, and fails where it cannot build a
starting object or where only a pattern determines a valid value. Every count
of witnessed changes is thus a lower bound, and 2,391 candidates could not be evaluated at all. We
assume that every tool present when we first observe a server was approved and
that the user approves every decision demand. Our data contain no calls, so we
cannot say how often a widened input is used, nor how often a real call would fail. Our
evaluation counts flagged changes, not prompts per user or task success, and our
defense replays score one witness per change. Our host runs use a scripted model,
one test server and three hosts at one build each, so we draw no conclusion about
usability; this paper is a measurement study. We count change events, which
weighs a replicated edit once per registry entry; the other units of
Section~\ref{sec:concentration} reduce this effect but do not identify operators.

The window covers 27 observation dates, so a stored grant in our replay is at most that old, and we
have not measured longer retention or a later snapshot. The probe is
unauthenticated and runs daily, so a server may show an
authenticated user a different list, and a change reverted within a day is
invisible to us. We audited nine clients at one commit each, and the audit does not
describe any other version. The envelope does not defend against
description-borne attacks or against malicious values inside the approved shape.
Our security labels rest on a sample of 313 changes and judge the widened part from its
text, not from what the server does with it. The annotators and the adjudicator
are language models; their disagreements run mostly one way, and the author
check found relevant labels that the text does not support. No security expert
labelled any item, and we verified no claimed effect against an implementation,
so the labels are exploratory. Our intervals cover sampling only.

One deterministic pipeline computes every number; two runs under different hash
seeds agree, which rules out run-to-run variation but not a systematic error.
Appendix~\ref{app:census} reports the errors that independent checks found and we corrected.

%======================================================================
\section{Conclusion}
\label{sec:conclusion}

In this paper, we measured how often a remembered tool approval no longer covers
what real MCP servers accept, whether it can matter, and what existing defenses
flag, let through and break on the same changes. Three real hosts ran a changed
tool without asking again, and more than a quarter of tool-list changes have a
witness against the grant that a name-keyed host retains. Model-based estimates
suggest that, outside one publisher, a substantial share of this widening
may expand what a tool can reach or do. We replayed 17 existing defenses through
their own code, each under its own approval rules. Among the shipped systems we ran, the ones that hold a changed tool hold on most changes; those that flag fewer let widened calls through, adopt
description changes without telling the user, or refuse tools without asking.
Enforcing the approved schema, with a prompt on any description or output
change, lets no witness through and flags every description-only change, digits
included, while holding on four fifths of changes, but it still breaks some tools
silently. We think the next step is a protocol-level identity
for tool definitions.

\bibliographystyle{ACM-Reference-Format}

\clearpage
\appendix

\section*{Ethics Statement}
We use a public CC-BY dataset of the tool lists that servers publish to any
client. It contains no user data, calls or credentials, and we sent no requests
to the servers. We describe affected servers by their function, not by name, and
our outputs do not copy tool descriptions except for the labelled sample, whose
public descriptions the annotators needed. Our client audit reads public source
code. We ran the SDK check and the host runs against a local test server, with
a mock model and no network access beyond fetching the pinned host builds.

\section*{Open Science Statement}
The anonymous review link is not included in this preprint.
The census uses the public snapshot. The independent probe and replay totals
in Appendix~\ref{app:census} and the earlier detector's sample results are
recorded values. The defense analysis rescores recorded decisions; it does
not rerun third-party code. The recorded-analysis reader does not rerun the
SDK check, client audit, or host experiments.

\section{Census Details and Validation}
\label{app:census}

\paragraph{Search.} When the earlier schema requires properties that the later
one does not, we repeat the search from an object that holds only the later
schema's required properties. Without it, a change that drops two required
properties at once can go unwitnessed. Validation raises an error on 2,391
candidates, mostly because a \texttt{pattern} is not a valid regular expression
for the validator. A schema can also fail the validator's own meta-schema check
while instance evaluation succeeds: 59 distinct served input schemas fail it, mostly
through Unicode-property escapes in a \texttt{pattern}. They touch 17 witness changes;
without them, 6,289 witness changes remain. Every validator we build uses a registry that refuses
retrieval, and a regression test checks that validation contacts no network
endpoint. An enforcing client must disable retrieval explicitly, and it must
refuse a call when validation raises an error. When we treat an undeclared
schema as Draft~7 instead of 2020-12, the widening count stays at 5,311.

\begin{table}[h]
\caption{Witness-search coverage over the input-changed tool pairs, by cohort. A
usable starting object exists for almost every pair; package pairs lack one more
often.}
\label{tab:coverage}
\small
\begin{tabular}{@{}lrrr@{}}
\toprule
Tool pairs & Remote & Package & All \\
\midrule
Searched & 98,869 & 6,455 & 105,324 \\
Start accepted by new schema & 96,987 & 6,071 & 103,058 \\
Start accepted by old schema & 97,049 & 6,079 & 103,128 \\
Start accepted by both & 96,723 & 6,000 & 102,723 \\
No start for new schema & 1,882 & 384 & 2,266 \\
Joint variation ran & 216 & 31 & 247 \\
Some candidate raised an error & 39 & 8 & 47 \\
With a widening witness & 76,884 & 1,820 & 78,704 \\
\bottomrule
\end{tabular}
\end{table}

\paragraph{Independent checks.} An independent probe, written separately, was run
against the first version of our census, which lacked the second starting object
above and found 5,042 widening changes. The independent probe found 4,416. It missed 637 of the first
census's changes, and it found 11 that the first census missed. Ten of those 11 drop several
required properties at once, which led us to add the second starting object; the
eleventh is a tightening under its declared dialect. We therefore read this
check as soundness on the overlap, not completeness, and we did not determine why
the independent probe missed the 637. Adding the second starting object raised our count to
5,056. The validated starting objects and joint variation of Section~\ref{sec:census} then raised it
to 5,311. An independent replay of the stored grant, with its own state
machine, found 4,415 adjacent and 5,186 stored-grant widening changes, i.e., 83.1\% and 82.2\% of
our current counts. These totals are recorded, and the artifact cannot rerun
them. We did not reconcile either total with ours change by change, so both gaps
are unexplained, and we do not use these totals to validate our counts.

\paragraph{Corrections.} We corrected the following errors in our pipeline. The
lifetime replay first counted states rather than changes (7,778). It first took
the initial grant from a later tool set than the rule of
Section~\ref{sec:replay}, which changed the headline by 4. A first envelope
projected the approved schema onto its root \texttt{properties} and
\texttt{required} list and admitted a widening witness in 9 changes. The domain of
the all-fail tests and the traversal of declared names were also corrected; these
changed no count. Each case is now a regression test.

\section{Intended-Workflow Runs}
\label{app:intended}

Table~\ref{tab:intended} lists the live runs. Each defense sits where its
documentation puts it; the user approves the first version, the server changes,
and the scripted model calls the tool, even when it is not listed. After a hold
we run the defense's approval command and call again. A validity check confirms
that the defense was in the path in every phase and that repetitions agree.

Two further histories ran twice each. With two tools, one widened,
mcp-context-protector's review printed ``already trusted'', changed nothing, and
the widened tool stayed refused while the other kept working; the replay agrees.
Behind Pipelock (block), Goose re-listed on a list-changed notification, got the
error and dropped all the server's tools. Without a notification it kept its
cached list, and the widened call reached the server; a raw client calling cached
names after the error was forwarded.

\begin{table}[h]
\caption{Intended-workflow runs, two repetitions each (identical outcomes).
Held: the changed tool is held. Benign: a benign call is refused while held.
Approved: the defense's own approval command succeeded and the next call
reached the server. Widened: the widened argument reached the server while held
/ after approval. Replay: the replay adapter gives the same outcome.}
\label{tab:intended}
\footnotesize
\setlength{\tabcolsep}{3pt}
\begin{tabular}{@{}llccccc@{}}
\toprule
Defense & Case & Held & Benign & Approved & Widened & Replay \\
\midrule
mcp-context- & control & no & no & -- & -- & yes \\
protector & widening & yes & yes & yes & no / yes & yes \\
 & description & yes & yes & yes & -- & yes \\
 & removal, re-add & yes & yes & yes & no / yes & yes \\
 & rename & yes & -- & yes & -- & yes \\
\midrule
mcpproxy-go & control & no & no & -- & -- & yes \\
(manual) & widening & yes & yes & yes & no / yes & yes \\
 & description & yes & yes & yes & -- & yes \\
 & removal, re-add & yes & yes & yes & no / yes & yes \\
 & rename & yes & -- & yes & -- & yes \\
\bottomrule
\end{tabular}
\end{table}

\section{Client Audit Locations}
\label{app:audit}
\raggedright

All paths are relative to the repository root at the pinned commit.

\paragraph{Goose (\texttt{361003ea3263}).} An ``always allow'' answer is handled
in \path{crates/goose/src/agents/state_machine/ops_tool_approval.rs}, lines
61--64, which call \path{update_permission_manager} with the tool name
(\path{crates/goose/src/tool_inspection.rs}, lines 139--147). The decision is
stored in \path{always_allow: Vec<String>} (\path{crates/goose/src/config/permission.rs},
line 30) and looked up by \path{get_user_permission} (same file, line 77),
called with the tool name in \path{crates/goose/src/permission/permission_inspector.rs},
line 164, and \path{crates/goose/src/acp/server/tools.rs}, line 32. The
argument-hash store is \path{crates/goose/src/permission/permission_store.rs}
(key built at lines 80--82, hash at 117--118); it is re-exported at
\path{crates/goose/src/permission/mod.rs}, line 10, and referenced nowhere else.

\paragraph{Zed (\texttt{0373366f43e3}).} Rules are looked up with
\path{permissions.tools.get(tool_name)} in
\path{crates/agent/src/tool_permissions.rs}, line 265. ``Always'' answers for
MCP tools carry the option identifier \path{always_allow_mcp:{tool_id}}
(\path{crates/agent/src/thread.rs}, line 6085) and are persisted by
\path{persist_permission_outcome} (same file, lines 6941--6975).

\paragraph{Continue (\texttt{5522c6f44ca0}).} The policy is looked up as
\path{toolPolicies[toolCall.function.name]} in
\path{gui/src/redux/thunks/evaluateToolPolicies.ts}, lines 30--34, and set by
\path{setToolPolicy}, keyed by tool name, in \path{gui/src/redux/slices/uiSlice.ts},
lines 84--93; the store is persisted with \path{redux-persist}
(\path{gui/src/redux/store.ts}, lines 11--15).

\paragraph{Cline (\texttt{1facdca6e7f4}).} Command-line policy map:
\path{apps/cli/src/runtime/tool-policies.ts}, lines 30--47. IDE per-server list:
\path{apps/vscode/src/services/mcp/McpHub.ts}, lines 890--899 (applied by name
on every listing) and 1786--1820 (persisted on toggle). IDE approval path:
\path{apps/vscode/src/sdk/sdk-tool-policies.ts}, lines 30--37 and 62--65, with
\path{apps/vscode/src/sdk/sdk-interaction-coordinator.ts}, line 119. Agent
Client Protocol session flag: \path{apps/cli/src/acp/acpAgent.ts}, line 86.

\paragraph{LibreChat (\texttt{8d3da9bbb220}).} Remembered ``always allow'' names
per conversation: \path{packages/api/src/agents/hitl/allow.ts}, lines 11--12,
140--156 and 172--225. Agent grants bound to a digest of name, parameters and
description: \path{packages/api/src/tools/approval.ts}, lines 48--60, and
\path{packages/api/src/agents/hitl/modes.ts}, lines 76--113. Administrator allow, ask, and deny lists matched by name:
\path{packages/api/src/agents/hitl/policy.ts}, lines 163--185.

\paragraph{open-webui (\texttt{f7ac7ee10962}).} We located the approval mode but
no per-tool store. The backend selects the mode in
\path{backend/open_webui/main.py}, lines 1305--1312, and defaults it to full
access in \path{backend/open_webui/utils/middleware.py}, lines 5737--5741; the
per-call confirmation, carrying the tool name and arguments, is at lines
3134--3148 of the same file. The two modes are offered in
\path{src/lib/components/chat/MessageInput/InputMenu.svelte}, lines 56--67. We
searched the backend and frontend for a persisted per-tool decision and did not
find one.

\paragraph{VS Code (\texttt{fd8b3a055c06}).} The session, workspace and profile
answers store the tool identifier with \path{setAutoConfirmation} in
\path{src/vs/workbench/contrib/chat/browser/tools/languageModelToolsConfirmationService.ts},
lines 380--410, and the lookup is at lines 247--289 of the same file. The
identifier is the server prefix plus the tool name
(\path{src/vs/workbench/contrib/mcp/common/mcpServer.ts}, lines 1340--1347).
A changed definition is registered again under the same identifier in
\path{src/vs/workbench/contrib/mcp/common/mcpLanguageModelToolContribution.ts},
lines 142--176.

\paragraph{Codex CLI (\texttt{e58bf8f5233b}).} The approval key holds the server
and the tool name (\path{codex-rs/core/src/mcp_tool_call.rs}, lines 1985--2014),
and the persistent answer is written to the configuration file at lines
2578--2614 of the same file. The stored mode is read back by tool name with
\path{tool_approval_mode} (\path{codex-rs/codex-mcp/src/server.rs}, lines
494--501). Re-listing after a list change is behind a feature that is off by
default (\path{codex-rs/features/src/lib.rs}, lines 1743--1748).

\paragraph{Gemini CLI (\texttt{b9e9d21201c4}).} Session approvals are kept in a
set keyed on the server or on server and tool
(\path{packages/core/src/tools/mcp-tool.ts}, lines 346--384). Persistent
approval needs \path{enablePermanentToolApproval}, which is false by default
(\path{packages/cli/src/config/settingsSchema.ts}, lines 1882--1890). A
server's \path{trust} flag becomes a wildcard allow
(\path{packages/core/src/policy/config.ts}, lines 564--583).

\end{document}